\documentclass[reprint,prl,twocolumn,nofootinbib,twoside,showpacs,superscriptaddress,tightenlines,floatfix,aps]{revtex4-2}
\usepackage[T1]{fontenc}
\usepackage[utf8x]{inputenc}
\usepackage[T1]{fontenc}
\usepackage[normalem]{ulem}
\usepackage{color}
\usepackage{xcolor}
\usepackage{bm}
\usepackage{tikz}
\usetikzlibrary{arrows.meta,positioning}
\usepackage{mathtools}
\usepackage{dsfont}
\usepackage{nicefrac}
\usepackage{hyperref}
\hypersetup{
    allcolors=blue,
    colorlinks=true,
    bookmarks=true,
    pdfpagemode=FullScreen,
}
\usepackage{ulem}
\usepackage{tikz}
\usepackage[compat=1.1.0]{tikz-feynman}
\usepackage{graphicx} 
\usepackage{bm}
\usepackage{physics}
\usepackage{txfonts}
\usepackage{mathrsfs}
\usepackage{amsmath}
\usepackage{feynmf}
\usepackage{comment}
\usepackage{xcolor}
\usepackage{upgreek}
\usepackage{hyperref}
\hypersetup{
    allcolors=blue,
    colorlinks=true,
    bookmarks=true,
    pdfpagemode=FullScreen,
}
\usepackage{cancel}

\begin{document}
\title{Triviality doesn't (always) mean Gaussianity}

\author{Sankarshan Sahu}
\affiliation{
Laboratoire de Physique Th\'eorique de la Mati\`ere Condens\'ee, UPMC,
CNRS UMR 7600, Sorbonne Universit\'e, 4, place Jussieu, 75252 Paris Cedex 05, France
}
\author{Ivan Balog}
 \affiliation{Institute of Physics, Bijeni\v{c}ka cesta 46, HR-10001 Zagreb, Croatia}
\author{Bertrand Delamotte}
\affiliation{
Laboratoire de Physique Th\'eorique de la Mati\`ere Condens\'ee, UPMC,
CNRS UMR 7600, Sorbonne Universit\'e, 4, place Jussieu, 75252 Paris Cedex 05, France
}
\author{Adam Ran\c con}
 \affiliation{
Univ.\ Lille, CNRS, UMR 8523 -- PhLAM -- Laboratoire de
Physique des Lasers Atomes et Mol\'ecules, F-59000 Lille, France
}
\affiliation{Institut Universitaire de France}
\date{\today}
\begin{abstract}
Critical phenomena above the upper critical dimension are commonly regarded as essentially mean-field: the renormalization-group flow approaches the Gaussian fixed point, and the critical exponents take their classical values. One might therefore expect critical order-parameter fluctuations to be Gaussian as well. Here we show that for periodic boundary conditions this expectation is incorrect. Using the exactly solvable
large-$n$ limit of the $O(n)$ model, we determine the universal critical
finite-size probability distribution functions (PDFs) of the order parameter at
and above the upper critical dimension, $d_c=4$. We find that a continuous family of non-Gaussian PDFs exists, because the infinite-size limit and the
critical limit ($T\to T_c$) do not commute. We argue that this result holds for all $n$, including $n=1$ (the Ising model).
\end{abstract}

\maketitle

Few field theories bridge statistical mechanics and high-energy physics as directly as the scalar $\phi^4$ theory. It provides the universal continuum description of the Ising universality class  while simultaneously constituting the sector of the Standard Model responsible for electroweak symmetry breaking. This dual role has left a lasting mark on both fields, where the same action acquires strikingly different physical interpretations depending on the context.

In statistical mechanics, Wilson's renormalization group (RG) offers the most powerful framework for understanding the critical and near-critical behavior of this theory: the flow of effective actions under successive coarse-graining directly encodes the scaling behavior near the critical point.

Dimensional analysis reveals that the quartic interaction is relevant below four dimensions, marginal in four dimensions, and irrelevant above the upper critical dimension ($d_c=4$). As a result, the infrared behavior is governed by the interacting Wilson--Fisher fixed point for $d<4$, whereas the Gaussian fixed point becomes stable for $d\ge 4$, yielding mean-field critical exponents together with logarithmic corrections at $d=4$.

The fate of the theory in four and higher dimensions, however, extends well beyond the determination of critical exponents. Beginning with the pioneering works of Aizenman and Fröhlich \cite{PhysRevLett.47.1, FROHLICH1982281}, and culminating in recent rigorous results on the four-dimensional Ising and ($\phi^4$) models \cite{Aizenman2021,Aizenman2022, Panis2023}, it has been established that the continuum scaling limit is Gaussian for all temperatures greater than or equal to the critical temperature $T_c$. In other words, denoting $\xi_\infty$ the correlation length and $L$ the system size,  the correlation functions of the Ising model and $\phi^4$ theory defined on the lattice, or the correlation functions of blocks of spins of size $l$ with $l \leq \xi_\infty \ll L$ tend to those of a Gaussian theory as $l \to \infty$ for dimensions $d\ge4$. This phenomenon is commonly referred to as the triviality of the $\phi^4$ theory for $d\ge4$.

From the perspective of statistical mechanics, triviality explains why at criticality the large length scale  behavior of the theory in $d\ge4$ is ultimately described by a free massless field theory, despite the presence of microscopic interactions. In high-energy physics, the same phenomenon acquires a fundamentally different interpretation. Since the  $\phi^4$ coupling grows towards the ultraviolet, both perturbation theory and nonperturbative techniques predict the appearance of a Landau pole at finite energy. Requiring a well-defined continuum limit therefore forces the renormalized coupling to vanish as the ultraviolet cutoff $\Lambda$ is removed, implying that a pure four-dimensional scalar field theory cannot exist as a fundamental, that is, in the continuum limit, interacting theory \cite{CALLAWAY1988241}. This observation has had far-reaching consequences, most notably through the triviality bounds on the Higgs sector of the Standard Model \cite{SEKHARCHIVUKULA1999244}. 

Despite this long-standing understanding, a fundamental question remains: how can a theory whose continuum limit is Gaussian nevertheless exhibit a phase transition, which intrinsically relies on non-Gaussian interactions? More specifically, can the non-Gaussian features underlying the transition survive in certain observables, even when correlation functions display Gaussian behavior?

In this Letter, we show that triviality does not tell the whole story, at least for periodic boundary conditions. While it characterizes the behavior of the correlation functions in the continuum limit, it does not determine the fluctuations that emerge when the thermodynamic limit, $L\to\infty$, and the critical limit, $\xi_\infty\propto |T-T_c|^{-\nu}\to\infty$, are approached simultaneously.

To resolve this apparent tension between triviality and non-Gaussianity, we investigate the universal probability distribution function (PDF) of the order parameter at criticality. Specifically, we consider the distribution of the sum of the spins: $\hat S=\sum_i\hat\sigma_i$ in ferromagnetic systems, or of the spatially integrated field $\int_x\hat\phi(x)$ in the $\hat\phi^4$ model, abusively called magnetization in the following, and we only use periodic boundary conditions. We focus on its dependence on $L$ and $\xi_\infty$ as both tend to infinity. Indeed, deviations of this PDF from the Gaussian form expected from the central limit theorem (CLT) for independent random variables provide a direct signature of non-Gaussian fluctuations that may persist despite triviality
in $d\geq 4$.

Finite-size scaling (FSS) has a long history and is by now well established in dimensions $d<4$ \cite{BREZIN1985867, refId0, xq7j-zll9}. Surprisingly, the situation is considerably less settled for $d\geq 4$, where the standard FSS framework developed below the upper critical dimension no longer applies. This is all the more remarkable given that the critical behavior is governed by the Gaussian fixed point in these dimensions. The underlying difficulty stems from the peculiar status of the $\phi^4$ coupling: although irrelevant in the renormalization-group (RG) sense, it cannot simply be set to zero, since doing so would eliminate the phase transition itself. Indeed, several physical observables are proportional to some power of this coupling which prevents setting it to zero. Consequently, the leading long-distance scaling properties of these quantities depend on the scaling of the $\phi^4$ coupling, despite its irrelevance. This phenomenon, known as dangerous irrelevance, fundamentally modifies for instance the hyperscaling relation $2-\alpha=\nu d$ between the critical exponents $\alpha$ and $\nu$ which is no longer valid for $d>d_c$, as well as  FSS. 

A striking manifestation of this latter modification is the behavior of the susceptibility at criticality  and its dependence on the boundary conditions. In $d>4$, with periodic boundary conditions, it behaves as $\chi(T_c,L)\sim L^{d/2}$, instead of $\chi(T_c,L)\sim L^{2-\eta}$ below $d_c$, with $\eta$ the anomalous dimension. Once the scaling of the dangerously irrelevant $\phi^4$ coupling is properly taken into account, the modified scaling relations and FSS forms can be derived, see Ref.~\cite{berche_phase_2022} for a review and references therein.

Beyond FSS, the noncommutativity of the limits  $L\to\infty$ and $T\to T_c$ plays a crucial role in determining the magnetization PDF, making it sensitive to the path along which criticality is approached.
In $d<4$ and with periodic boundary conditions, it has recently been shown that, in the joint limit $L,\xi_\infty\to\infty$ at fixed ratio between $L$ and $\xi_\infty$, the PDFs $P(\hat s=s,L,T)$, where $\hat s=\hat S/L^d$, converge to universal scaling functions of two variables:  $\zeta=\mathrm{sgn}(T-T_c)L/\xi_\infty$ and $\tilde s=sL^{(d-2+\eta)/2}$ [see Refs.~\cite{Balog_2022,PhysRevE.111.034128, Ran_on_2025,Sahu_2025, Sahu_2026, Felix_2026} and earlier works~\cite{Bruce1979, Bruce1992,Esser1995, Eisenriegler1987, Rudnick1985, Rudnick1998}]. Consequently, there exists a continuous family of universal critical PDFs parametrized by the ratio $\zeta=L/\xi_\infty$, with distinct branches corresponding to approaching criticality from the high- and low-temperature phases. In $d=3$, varying $\zeta$, these distributions exhibit a qualitative change in shape: they are unimodal for sufficiently large and positive $\zeta$, whereas they become bimodal below a critical value $\zeta_c(d=3)\simeq 2.1$.

Extending the above results to $d\geq 4$ turns out to be far from straightforward. For instance, the $\epsilon=4-d$ expansion used to compute the above PDFs in $d=3$ cannot be used in $d=4$ because it involves a $1/\epsilon$ term and therefore becomes singular in the limit $\epsilon\to 0$ \cite{Eisenriegler1987,Sahu_2025}. The aim of this Letter is to fill this gap. We start by presenting our analytical and numerical results and commenting on them, with technical aspects given in the End Matter.


We consider in the following the O($n$) model and define the rate function $I$ by $-L^{-d}\ln{P(\hat{\boldsymbol{s}}=\boldsymbol{s})}={I}(\check{\rho})$ with $\check{\rho}=s^2/2=|\boldsymbol{s}|^2/2$ and $\hat{\boldsymbol{s}}=\hat{\boldsymbol{S}}/L^d=\sum_i \hat{\boldsymbol{\sigma}}_i/L^d$  with $\hat{\boldsymbol{\sigma}}_i$ $n$-component unit vectors \cite{Ran_on_2025, Sahu_2025, Sahu_2026, Balog_2022, PhysRevE.111.034128}.  In the large $n$ limit, the rate function can be computed exactly in all dimensions up to two nonuniversal constants. Our main result is that for $d\ge4$: 
\begin{equation}\label{eq_rate_function}
    I_{\zeta}(\tilde{\rho})=\rm sgn(T-T_{c})\zeta^2\tilde{\rho}+\frac{\tilde{\rho}^2}{6},
\end{equation}
with
\begin{equation}
\begin{split}\label{zeta_MT}
\tilde \rho &\propto \sqrt{u(L^{-1})}\,L^{d/2} \, \check{\rho},\\
\zeta &\propto {\rm sgn}(\delta r)\left(\frac{L^{d}}{u(L^{-1})}\right)^{\frac14}\sqrt{|\delta r|},
\end{split}
\end{equation}
where $\delta r\propto T-T_c$ parametrizes the distance to the critical point, $u(L^{-1})$ is the renormalized dimensionful $\phi^4$ coupling constant which reaches a finite and nonuniversal limit when $L\to\infty$ in $d>4$ and behaves as $1/\ln({\Lambda L})$ in $d=4$. In Eq.~\eqref{zeta_MT}, the proportionality constants discussed above should be chosen such that the rate function is normalized as in Eq.~\eqref{eq_rate_function}. We argue in the End Matter that this result is also valid for all finite values of  $n$.

\begin{figure*}[t]
    \centering
    \includegraphics[width=\textwidth]{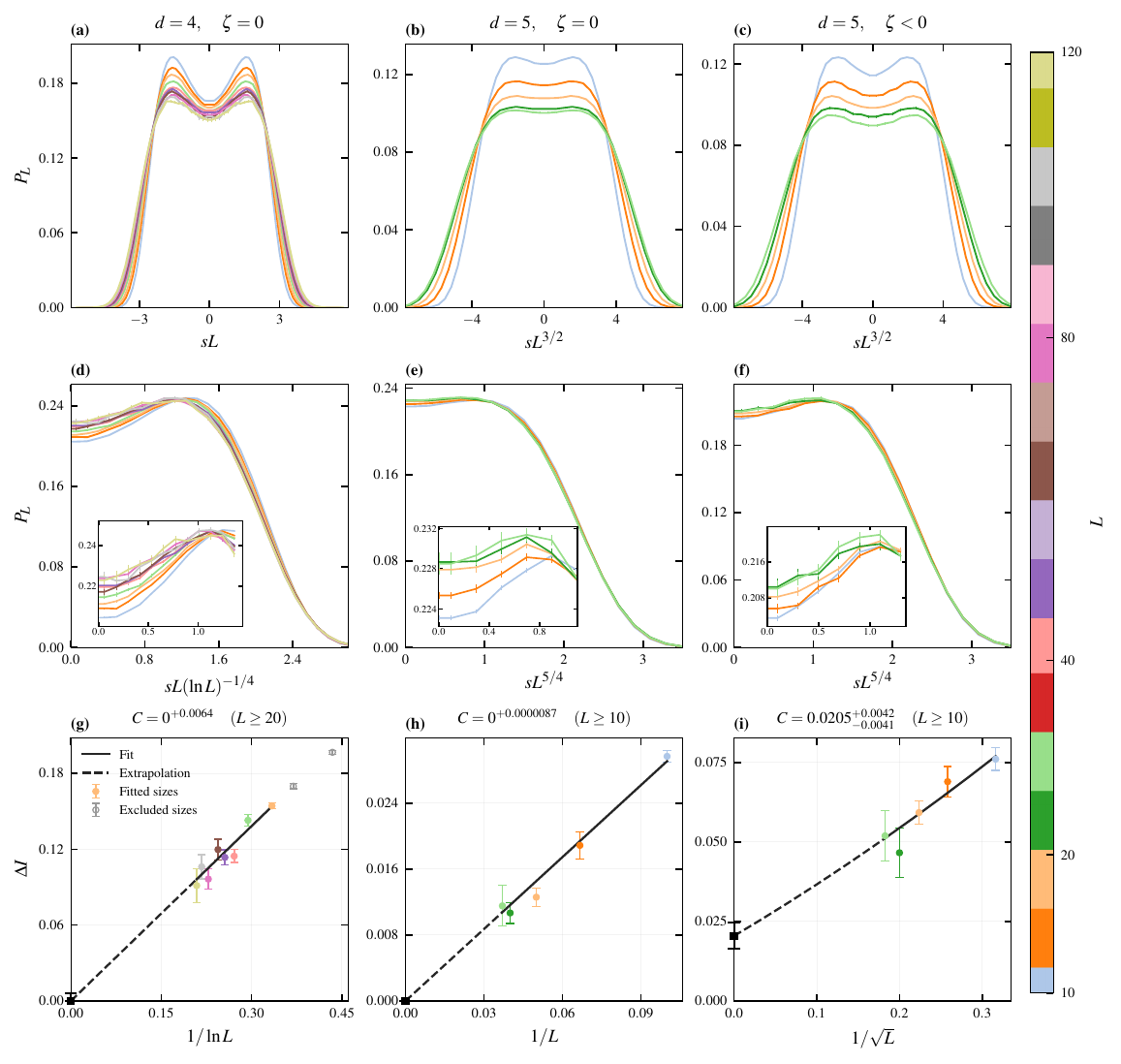}
    \caption{
    Magnetization distributions and finite-size scaling of $\Delta I=\ln[P_{\rm max}/P(0)]$ of the critical Ising model. 
    Columns correspond to: (left) $d=4$, $\zeta=0$ ($L=10,15,20,30,40,60,80,100,120$); (middle)
    $d=5$, $\zeta=0$ ($L=10,15,20,25,27$); (right) $d=5$, $\zeta<0$ ($L=10,15,20,25,30$).
    Top row: distributions rescaled using the naive rescaling $sL^{(d-2)/2}$.
    Middle row: distributions rescaled using $\tilde s=sL(\ln L)^{-1/4}$ for $d=4$
    and $\tilde s=sL^{5/4}$ for $d=5$. Insets are zooms on the central part of the PDFs.
    Colors indicate the system size $L$.
    Bottom row: $\Delta I=\ln[P_L(s_{{\rm max},L})/P_L(0)]$, with $s_{{\rm max},L}$ the position of the maximum of $P_L$. For $d=4$, the data are fitted to $C+A/\ln L$. For $d=5$, both datasets are fitted simultaneously to $C_\zeta+B_\zeta/\sqrt{L}+A_\zeta/L$, with the constraints $B_\zeta=2E\sqrt{C_\zeta}$ and $A_\zeta=E^2+DC_\zeta$, where $E$ and $D$ are common to both values of $\zeta$ (see End Matter). Open gray symbols indicate excluded sizes. Black squares show the extrapolation to infinite size. At $\zeta=0$, the extrapolation of $\Delta I$ to the thermodynamic limit is consistent with zero in both $d=4$ and $d=5$, in agreement with our analytical prediction. In $d=5$, this conclusion is robust against variations of the fitting range, although the uncertainty on the extrapolated value increases when higher-order corrections to scaling are included.
    }
    \label{fig:magnetization-scaling}
\end{figure*}

The above expression for $I_{\zeta}(\tilde{\rho})$,  Eq.~\eqref{eq_rate_function}, clearly shows that, once again, a continuous family of universal PDFs emerges, all of which are non-Gaussian.  Four remarks are in order. 

First, all these rate functions retain a mean-field-like form: the fluctuations not being relevant at long distances, they do not qualitatively alter the shape of the rate functions, which therefore remain polynomials of order four in the field.

Second, as anticipated above, the nontrivial behavior for $d\geq 4$ concerns the finite-size scaling of the susceptibility, which characterizes the magnitude of magnetization fluctuations. At least for periodic boundary conditions, the fluctuations of $s$  scale as $L^{-d/4}$ for $d>4$, instead of  $L^{-\frac{d-2}2}$ as one would expect from the scaling below the upper critical dimension. This anomalous scaling has been attributed in  \cite{Deng2022} and \cite{Liu_2025}  to the possibility of correlated spin clusters wrapping nontrivially around the torus for $d>4$. It is interesting to notice that consistently, $\zeta$ grows with $L$ much more strongly than in $d<4$.

Third, the critical value $\zeta_c$ separating unimodal from bimodal PDFs vanishes identically for all $d\geq 4$. This is consistent with the behavior below the upper critical dimension, where $\zeta_c>0$ but $\zeta_c\to 0$ as $d\to 4^-$, as follows from the $\epsilon=4-d$ expansion~\cite{PhysRevE.111.034128},
\begin{equation}\label{zetac_1L_n}
    \zeta_c \simeq
    \sqrt{8\pi^2\,\epsilon\,\frac{n+2}{n+8}\,\mathcal{F}_4(0)},
\end{equation}
where $\mathcal F_4(z)$ is defined in the End Matter. This leading-order result becomes asymptotically exact as $\epsilon\to 0^+$.


Fourth, the existence of an infinite family of universal critical PDFs, whose form depends on how the joint limit $L,\xi_\infty\to\infty$ is taken, can be understood intuitively. We now provide a qualitative explanation. We consider the three-dimensional Ising model in the high-temperature phase, which is simpler because $\zeta = L/\xi_\infty$. The dependence of the PDFs on $\zeta$ has a simple physical interpretation: the typical fluctuations of $\hat{s}$ must depend on the ratio of $L$ and $\xi_\infty$, even when both diverge.  Indeed, when $\xi_\infty\ll L$ and $T>T_c$, the typical configurations of the system can be viewed as a collection of large blocks within which spins are strongly correlated, whereas correlations between different blocks are weak. The central limit theorem (CLT) should therefore apply to the typical fluctuations of $\tilde{s}_{\rm CLT}=\hat{s}L^{d/2}$, yielding a Gaussian form near $\tilde s=0$: $P(\hat{s}=s)\sim \exp(-\tilde{s}_{\rm CLT}^2/2\chi)$, where $\chi$ is the susceptibility. Close to criticality, $\chi\simeq\bar{\chi}\xi_\infty^{2-\eta}$ with $\bar\chi$ a finite amplitude independent of $L$ in the large $L$ limit, so that $P(\hat{s}=s)\sim \exp(-\tilde{s}^2\zeta^{2-\eta}/2\bar{\chi})$. Thus, the CLT is recovered for $\zeta\gg1$, at least in the central part of the distribution, while deviations from Gaussianity corresponding to rare configurations may, and actually do, persist in its tails. Conversely, when $\xi_\infty\gg L$, correlations extend across the entire finite-size system, preventing the spins from behaving as independent random variables and maximizing the violation of the CLT. In particular, the PDF for $\zeta\to0$ is bimodal in $d=3$. As expected, the bimodal structure persists as $T\to T_c^-$ for all negative values of $\zeta$. This physical picture is borne out by numerical results \cite{Sahu_2025, Sahu_2026,Balog_2022} in $d=3$ and should hold in $d\ge4$ with the subtlety that for periodic boundary conditions clusters of correlated spins can wrap around the torus of size $L$ and change the definition of $\zeta$, see \cite{Panis2023,Deng2022} and point two above. 

To validate our analytical results and assess their robustness for finite values of $n$, we have performed numerical simulations of the PDF of the Ising model with periodic boundary conditions for $\zeta=0$ in $d=4$ and $d=5$, as well as for $\zeta<0$ in $d=5$ (see End Matter for details about the simulations). These simulations serve two purposes. First, we aim to demonstrate that convergence of the PDF as $L$ increases is obtained only when the appropriate scaling variable $\tilde{s}$, defined in Eq.~\eqref{zeta_MT}, is used. Second, they provide numerical evidence that $\zeta_c=0$ in both $d=4$ and $d=5$. 

The top row of Fig.~\ref{fig:magnetization-scaling} clearly shows that, in both $d=4$ and $d=5$, the PDFs for $\zeta=0$ and $\zeta<0$ do not converge when expressed in terms of the naive scaling variable $\tilde{s}=s L^{(d-2+\eta)/2}$ ($\eta=0$), which applies for $d<4$. In contrast, convergence is observed when the PDFs are plotted in terms of the appropriate scaling variable defined in Eq.~\eqref{zeta_MT}, as shown in the middle row of the figure. As expected, convergence is slower in $d=4$ than in $d=5$, reflecting the logarithmic corrections to scaling in $d=4$, as opposed to the power-law corrections in $d=5$, see the End Matter. Finally, the bottom row shows the system-size dependence of the ratio between the maximum value of the PDF and its value at the origin. Clearly, a maximum at the origin implies that the PDF is unimodal rather than bimodal and we prefer to compute this quantity rather than the curvature of the PDF at $\tilde\rho=0$, which is calculated with less numerical precision. We have plotted the logarithm of this ratio, which provides a measure of the evolution of the rate function with system size $L$. As shown in the bottom row of Fig.~\ref{fig:magnetization-scaling}, the extrapolation to the thermodynamic limit is consistent with the maximum of the PDF occurring at the origin for $\zeta=0$, provided that the appropriate scaling of this quantity is used, see End Matter. Conversely, for $\zeta<0$, the extrapolation in $d=5$ rules out a maximum at the origin, providing evidence that the PDF remains bimodal in the thermodynamic limit. All these results confirm the analytical expression in Eq.~\eqref{eq_rate_function} and clearly show that the PDFs in $d\ge 4$ are non-Gaussian, are mean-field like and have $\zeta_c=0$.

To conclude, we have shown, both analytically in the large-$n$ limit and numerically for $n=1$, that, for $d\geq4$ and periodic boundary conditions, the joint thermodynamic and critical limits give rise to a continuous family of universal magnetization PDFs for the $O(n)$ models. These PDFs depend on two scaling variables: the first describes the rescaled magnetization, while the second encodes the specific path along which the thermodynamic and critical limits are approached. Despite triviality, all these PDFs are non-Gaussian, a striking feature that originates from the dangerous irrelevance of the $\phi^4$ coupling for $d\geq 4$.  Nevertheless, they retain a mean-field character, in the sense that they are exponentials of fourth-order polynomials in the magnetization. 

Since the only dependence of our results on $n$ enters through the RG flows, which determine both the value of  $u(L^{-1})$ and $\xi_\infty$, all the features of the PDFs obtained in the $n\to\infty$ limit remain valid at finite $n$. Although our numerical results cannot probe all of these features, they are in full agreement with the analytical predictions wherever a direct comparison is possible.  We further find analytically and confirm numerically for $n=1$ on some examples that, in sharp contrast with the $d<4$ case, the PDFs are always unimodal when criticality is approached from the high-temperature phase and always bimodal when approached from the low-temperature phase.

The nontrivial features of these PDFs are entirely encoded in the scaling variables, whose expressions differ fundamentally from those of their $d<4$ counterparts, see Eqs.~\eqref{zeta_MT}. Periodic boundary conditions play a crucial role in this respect, as they allow for correlations to grow as $L^{d/4}$ for $d>4$, rather than as $L^{(d-2+\eta)/2}$ for $d<4$. An interesting direction for future work would be to investigate the corresponding PDFs under free boundary conditions, and, in particular, to determine whether bimodal distributions can also arise in that case. 

Another interesting direction for future research would be to develop a unified RG framework capable of describing the flows of arbitrary physical quantities in any spatial dimension. The standard definition of dimensionless renormalized couplings, while ideally suited to determining fixed points, critical exponents, and scaling functions for $d<d_c$, fails to capture the subtle role played by dangerously irrelevant couplings for $d\geq d_c$. This limitation is particularly striking in the context of magnetization PDFs for $d>d_c$. In $d=3$, the rate function at $\zeta=0$ is quantitatively close to the fixed-point potential, as shown in Ref.~\cite{Balog_2022}, the difference arising entirely from the contribution of the zero-momentum mode to the RG flow. This correspondence breaks down for $d\geq d_c$, where the fixed-point potential vanishes identically and therefore bears little resemblance to the nonzero fourth-order polynomial obtained in Eq.~\eqref{eq_rate_function}. The same difficulty manifests itself in the conventional $\epsilon=4-d$ expansion, which becomes singular as $\epsilon\to 0^+$, a rather paradoxical situation. The dangerous irrelevance of the leading non-Gaussian coupling(s) will undoubtedly be central to the construction of such a framework. The main challenge will be to incorporate this subtle but essential feature into the definition of the dimensionless renormalized coupling(s), thereby identifying a natural choice that remains appropriate on both sides of the upper critical dimension.

Finally, we emphasize that, for the $\phi^4$ theory, considering dimensions above the upper critical dimension is merely of academic interest. However, a number of systems, both at thermal equilibrium and out of equilibrium, have upper critical dimensions as low as three, such as, for instance, the tricritical O$(n)$ models 
\cite{ZinnJustin2002}, 
the tricritical directed percolation \cite{Lubeck2006}, the uniaxial ferroelectrics \cite{Larkin1969},  or even two such as several branching and annihilating random walks \cite{Cardy1998} or the transition between the smooth and the rough phases in the Kardar-Parisi-Zhang equation \cite{Kardar1986}. For such systems, the study of PDFs at and above the upper critical dimension is not merely a theoretical question but an experimentally accessible one.

\paragraph{Acknowledgments}
A.R. and I.B. are supported by the project HRZZ-IP-10-2022-9423. I.B. acknowledges support from the project “Implementation of cutting-edge research and its application as part of the Scientific Center of Excellence for Quantum and Complex Systems, and Representations of Lie Algebras”, Grant No. PK.1.1.10.0004, co-financed by the European Union through the European Regional Development Fund - Competitiveness and Cohesion Programme 2021-2027, and the support of the INFaR and FrustKor projects financed by the EU through the National Recovery and Resilience Plan (NRRP) 2021-2026 and the KaCIF project, co-financed by the Croatian Government and the European Union through the European Regional Development Fund---Competitiveness and Cohesion Operational Program (Grant No. KK.01.1.1.02.0012). A.R. has benefited from the financial support of the Grants No. ANR-24-CE30-6695 FUSIoN, ANR-24-CE47-4949 UniQ-RingS, ANR-23-PETQ-0001 Dyn1D as part of the France 2030 program.
\bibliography{bibli}
\bibliographystyle{apsrev4-1}

\newpage

\section*{End Matter}

\subsection*{Large $n$ calculation}

We now show the derivation of Eq.~\eqref{eq_rate_function} in the large-$n$ limit, and we will argue later on that this result holds for any value of $n$. The PDF is given by
\begin{equation}\label{P_N_New_1}
P(\hat{\boldsymbol{s}}=\boldsymbol{s})
=
\mathcal{N}
\int
\mathcal{D}\hat{\boldsymbol{\phi}}\,
\delta
\left(
\boldsymbol{s}
-\hat{\boldsymbol{s}}
\right)
e^{-\mathcal{H}[\hat{\boldsymbol{\phi}}]},
\end{equation}
where $\hat{\boldsymbol{\phi}}$, $
\hat{\boldsymbol{s}}$ and $\boldsymbol{s}$
are $n$-component vectors with
$\hat{\boldsymbol{s}}=L^{-d}\int_x
\hat{\boldsymbol{\phi}}(x)$ and:
\begin{equation}
    \mathcal{H}[\hat{\boldsymbol{\phi}}] = \int_{L^d}\frac{1}{2}\left({\nabla}\hat{\phi}_{i}\right)^2+\frac{1}{2}r_{0}\hat{\phi}_{i}^2+\frac{u_{0}}{4!n}(\hat{\phi}_{i}^2)^2 ,
\end{equation}
where Einstein summation convention has been used.

Using the Fourier representation of the $\delta$-function and introducing the auxiliary fields
\(\check{\lambda}(x)\) and \(\hat{\rho}(x)\), Eq.~\eqref{P_N_New_1} becomes 
\cite{Ran_on_2025,SciPostPhys.18.4.119}:
\begin{align}
    P(\boldsymbol{s})
	&=
	\int
	\mathcal{D}\hat{\boldsymbol{\phi}}\,
	\mathcal{D}\check{\lambda}\,
	\mathcal{D}\hat{\rho}\,
	d\boldsymbol{h}\,
	\exp
	\Bigg\{
	-\int_x
	\left[
	\frac{1}{2}
	(\nabla\hat{\boldsymbol{\phi}})^2
	+
	\frac{i\check{\lambda}}{2}
	\hat{\boldsymbol{\phi}}^2
	\right]\nonumber\\
    &-\int_x
	\left[
	V(\hat{\rho})
	-
	i\check{\lambda}\hat{\rho}
	\right]
	+
	i\boldsymbol{h}\cdot
	\int_x
	\left(
	\boldsymbol{s}
	-
	\hat{\boldsymbol{\phi}}
	\right)
	\Bigg\},
\end{align}
with $V(z)=r_{0}z+u_{0}z^2/6n$. Thanks to the $O(n)$-symmetry, we can choose $\boldsymbol{s}$ to be in a preferred direction, and we decompose the stochastic field $\hat{\boldsymbol{\phi}}(x)$ and the vector $\boldsymbol{h}$ into longitudinal and transverse parts with respect to $\boldsymbol{s}$, i.e. $\hat{\boldsymbol{\phi}}
	=
	(\hat{\sigma},\hat{\boldsymbol{\pi}})$ and $
	\boldsymbol{h}
	=
	(h_\sigma,\boldsymbol{h}_\pi)$.  Integrating over the $\hat{\boldsymbol{\pi}}$ and $\boldsymbol{h}_\pi$ fields, we thus obtain: 
    \begin{widetext}
    \begin{align}
     \label{eq:P_1}
	P(\boldsymbol{s})
	=
	\int
	\mathcal{D}\hat{\sigma}\,
	\mathcal{D}\check{\lambda}\,
	\mathcal{D}\hat{\rho}\,
	dh_\sigma\,
	\exp
	\Bigg[
	-H_{\mathrm{eff}}
	&[\hat{\sigma},\check{\lambda},\hat{\rho}]
	+
	ih_\sigma
	\int_x
	(s-\hat{\sigma})
	-
	\frac{n-1}{2}
	\operatorname{Tr}
	\ln
	\check g_\pi^{-1}-
	\frac{n-1}{2}
	\ln
	\left(
	\int_{x,y}
	\check g_\pi(x,y)
	\right)
	\Bigg],
\end{align}
\end{widetext}

where

\begin{equation}
	\check g_\pi^{-1}(x,y)
	=
	\left[
	-\nabla^2+i\check{\lambda}(x)
	\right]\delta(x-y).
\end{equation}

The final logarithm in Eq.~\eqref{eq:P_1} comes from integrating over the transverse components of
\(\boldsymbol{h}\). It is precisely this term that removes the zero momentum
mode from the transverse fluctuation determinant. In the limit of large $n$, the saddle point evaluation of this integral becomes exact and we obtain:
\begin{equation}\label{saddle_1_EM}
\begin{split}
	\hat{\sigma}(x)=\hat{\sigma}=s,
\quad
	&i\check{\lambda}(x)\hat{\sigma}
	=i\check{\lambda}\hat{\sigma}
	=
	ih_\sigma,
\quad
	i\check{\lambda}
	=
	V'(\hat{\rho}(x))=
	V'(\hat{\rho})\\
	&\frac{\hat{\sigma}^2}{2}
	=
	\hat{\rho}
	-
	\frac{n}{2L^d}
	\sum_{q\neq0}
	\frac{1}{q^2+i\check{\lambda}}.
    \end{split}
\end{equation}
Because of the $O(n)$ symmetry, the PDF depends only on $\check{\rho}=s^2/2$ with  $s=|\boldsymbol{s}|$. 
Defining the quantity $-L^{-d}\ln{P(\boldsymbol{s})}={I}(\check{\rho})$ as the rate function \cite{Ran_on_2025, Sahu_2025, Sahu_2026, Balog_2022, PhysRevE.111.034128}, at the saddle point, we end up with $i\check{\lambda}=\check{W}(\check{\rho})\equiv I'(\check{\rho})$. Thus, Eq.~\eqref{saddle_1_EM}, now called the gap equation, becomes:
\begin{equation}\label{gap_Eq_rate_EM}
   \check{\rho}
	=
	\frac{3}{u_{0}}\left(\check{W}(\check{\rho})-r_{0}\right)
	-
	\frac{1}{2L^d}
	\sum_{q\neq0}
	\frac{1}{q^2+\check{W}(\check{\rho})},
\end{equation}
where a factor of $n$ has been absorbed into the definitions of $\check{\rho}$ and of $\check{W}(\check{\rho})$.

For $4<d<6$, we now define the renormalized coupling at scale $L^{-1}$: $u=u(L^{-1})$  and renormalized distance to
criticality $\delta r=\delta r(L^{-1})$ to absorb the UV divergences appearing in Eq.~\eqref{gap_Eq_rate_EM} in the following way:
\begin{align}\label{gapRN_d>4}
	&\frac{1}{u}
	=
	\frac{1}{u_0}
	+
	\frac{\Lambda^{d-4}}{3(d-4)(4\pi)^{d/2}},
	&\frac{\delta r}{u}
	=
	\frac{r_0}{u_0}
	+
	\frac{\Lambda^{d-2}}{3(d-2)(4\pi)^{d/2}}.
\end{align}
where $\Lambda$ is the UV cutoff and $u_0$ and $r_0$ are the bare couplings.
For $d=4$, they are defined as:
\begin{align}\label{gap_RNd=4}
    & \frac{1}{u}=\frac{1}{u_{0}}+\frac{1}{96\pi^2}\ln{\left(\Lambda^2 L^2\right)},
	& \frac{\delta r}{u}=\frac{r_{0}}{u_{0}}+\frac{\Lambda^2}{96\pi^2}
\end{align}

We notice that $u$ is dimensionful in $d>4$ and reaches a finite nonuniversal limit in the infrared even though the fixed point is Gaussian. This is different in $d=4$, where it is dimensionless, implying that it vanishes logarithmically when $L\to\infty$:
\begin{equation}
	u
	\simeq48\pi^2 \left(\ln({\Lambda L})\right)^{-1}.
\end{equation}

Using the renormalized parameters defined in Eqs.~\eqref{gapRN_d>4} and \eqref{gap_RNd=4} in Eq.~\eqref{gap_Eq_rate_EM} and multiplying it by a factor of $\sqrt{u}L^{d/2}$, one obtains the renormalized gap equation which reads
\begin{widetext}
for $4<d<6$:
      \begin{equation} \label{d>4rategap_EM}
        \sqrt{u}\check{\rho}L^{d/2}
	=3\left(\frac{\check{W}(\check{\rho})L^{d/2}}{\sqrt{u}}-\frac{\delta r L^{d/2}}{\sqrt{u}}\right)
	+\frac{\sqrt{u}}{2L^{d/2-2}}\mathcal{F}_{d}\left(\frac{\sqrt{u}}{4\pi L^{d/2-2}}\frac{\check{W}(\check{\rho})L^{d/2}}{ \sqrt{u}}\right),
  \end{equation}
and for $d=4$:
\begin{align}\label{d=4rategap_EM}
        \sqrt{u}\check{\rho}L^2
	&=
	3\left(\frac{\check{W}(\check{\rho})L^2}{\sqrt{u}}-\frac{\delta r L^2}{\sqrt{u}}\right)
-\frac{\sqrt{u}}{2}\left(\sqrt{u}\frac{\check{W}(\check{\rho})L^2}{16\pi^2\sqrt{u}}\left(\gamma+\ln{\sqrt{u}\frac{\check{W}(\check{\rho})L^2}{\sqrt{u}}}\right)-\mathcal{F}_{4}\left(\frac{\sqrt{u}}{4\pi}\frac{\check{W}(\check{\rho}) L^2}{\sqrt{u}}\right)\right),
    \end{align}
\end{widetext}
with $\mathcal{F}_{4}(z) = -\frac{1}{4\pi } \int_0^\infty dx~e^{-x z}\left(\vartheta^{4}(x)-1-x^{-2}\right)$  and ${\mathcal{F}}_d\left(z\right)	=-\int_0^\infty\frac{dx}{4\pi}\left(e^{-xz}\left(\vartheta^d(x)-1\right)-x^{-d/2}+x^{(2-d)/2}z\right)$, where $\vartheta(\sigma)=\sum_{j=-\infty}^{\infty}e^{-j^2\pi\sigma}$.\footnote{
As $d$ increases, more renormalized couplings need to be introduced for absorbing additional divergences. However, our conclusions will remain valid for arbitrary dimensions $d>4$. } 
Note that $\mathcal F_4(0)=\frac{2\ln2}{\pi^2}$ \cite{Borwein2014}.

Using the scaling variables defined in Eq.~\eqref{zeta_MT} and taking the limit $L\rightarrow\infty$ in Eq.~\eqref{d>4rategap_EM} and Eq.~\eqref{d=4rategap_EM}, one obtains
 \begin{equation}\label{I_prime}
     \tilde{\rho}=3\left(I'_{\zeta}(\tilde{\rho})-\rm sgn(T-T_{c})\zeta^2\right).
 \end{equation}
Integrating this gives the main result of our article, Eq.~\eqref{eq_rate_function}. 
Note that in both Eq.~~\eqref{d>4rategap_EM} and Eq.~\eqref{d=4rategap_EM}, the corrections to the mean-field drop off as $L\rightarrow\infty$. In Eq.~\eqref{d>4rategap_EM} this happens because all the corrections to the mean-field rate function are multiplied by a factor of $L^{-d/2+2}$ which vanishes in the limit $L\rightarrow\infty$ in $d>4$, while in Eq.~\eqref{d=4rategap_EM} the corrections to the mean field are multiplied by a factor of $\sqrt{u}$ which vanishes as $(\ln{L})^{-1/2}$ in the limit $L\rightarrow\infty$ in $d=4$. The important point is that this suppression occurs at every order in the $1/n$ expansion. For instance, at order $1/n$, the corrections are suppressed by a factor of $(L^{-d/2+2})^2$ for $d>4$, and by a factor of $u\sim (\ln{L})^{-1}$ at $d=4$. Consequently, all fluctuation corrections are effectively suppressed, and the mean-field result is recovered for any $n$. Thus, the result in Eq.~\eqref{eq_rate_function} holds true for any $n$ for all $d\geq 4$.

\subsection*{Finite-size corrections to scaling}

We now discuss finite-size corrections to scaling in more detail, as they are important for comparison with the numerical simulations.
We focus on the quantity $\Delta I=\ln[P_L(s_{{\rm max},L})/P_L(0)]$ ($s_{{\rm max},L}$ being the position of the maximum of $P_L$). For $\zeta\leq 0$ and $4\leq d<6$, expanding the gap equation to next-to-leading order yields
\begin{equation}
\tilde{\rho}=3\left[I'_{\zeta}(\tilde{\rho})+\zeta^2\right]+a_d\frac{\sqrt{u}}{L^{d/2-2}}+b_d\frac{u}{L^{d-4}}I'_{\zeta}(\tilde{\rho})+O\left(\frac{u^{3/2}}{L^{3(d/2-2)}}\right),
\end{equation}
where $a_d$ and $b_d$ are constants independent of $u$, $L$ and $\zeta$. Introducing $\delta_L=a_d\sqrt{u}/L^{d/2-2}$, the minimum of the rate function is located at $\tilde{\rho}_{{\rm min},L}=3\zeta^2+\delta_L$ to the order considered. We thus obtain
\begin{align}
  \Delta I(0)-\Delta I(L^{-1})&=\frac{3\zeta^4}{2}+\int_0^{3\zeta^2+\delta_L}I'_{\zeta}(\tilde{\rho})\,\mathrm{d}\tilde{\rho},\\
&=-a_d\zeta^2\frac{\sqrt{u}}{L^{d/2-2}}-\left(\frac{a_d^2}{6}-\frac{b_d\zeta^4}{2}\right)\frac{u}{L^{d-4}}.  
\end{align}
Note that the leading correction to scaling is different at $\zeta=0$ and $\zeta<0$. Recalling that $u$ reaches a finite limit for $d>4$ and behaves as $1/\ln L$ for $d=4$, the leading correction at $\zeta=0$ is of order $1/\ln L$ in $d=4$ and $1/L^{d-4}$ for $d>4$, whereas for $\zeta<0$ it is of order $1/\sqrt{\ln L}$ and $1/L^{d/2-2}$, respectively.

In particular, for $d=5$, we obtain
\begin{equation}
\Delta I(L^{-1})=C_\zeta+\frac{B_\zeta}{\sqrt{L}}+\frac{A_\zeta}{L}+O(L^{-3/2}),
\end{equation}
where the amplitudes are not independent but satisfy
\begin{equation}
B_\zeta=2E\sqrt{C_\zeta},\qquad A_\zeta=E^2+DC_\zeta,
\end{equation}
with $E=a_5\sqrt{u/6}$ and $D=-b_5u/3$, both independent of $\zeta$ (where $u$ now denotes its limiting value as $L\to\infty$). Motivated by these relations, we fit the numerical data simultaneously at $\zeta=0$ and $\zeta<0$, leaving both $C_\zeta$ free and nonnegative. The results are shown in Fig.~\ref{fig:magnetization-scaling}.

\subsection*{Monte Carlo simulations}

We performed Monte Carlo simulations of the nearest-neighbor Ising model with coupling $J$ in dimensions $d=4$ and $d=5$, using Wolff's cluster algorithm. We simulated at $T\simeq T_c$, with $T_c=6.6803040(4)J$ in $d=4$ \cite{lundowRevisingUniversalityClass2023} and $T_c=8.77848(6)J$ in $d=5$ \cite{lundowDiscontinuitySpecificHeat2015}, corresponding to $\zeta=0$. In $d=5$, we also considered a sequence of temperatures $T_L=T_c(1-L^{-5/2})$, corresponding to a fixed negative $\zeta$. Its numerical value depends on the correlation-length amplitude, which we have not determined. We typically sampled of order $10^7$ configurations per size, reaching $L=120$ in $d=4$ and $L=30$ in $d=5$. In particular, we collected up to $1.5\times10^7$ configurations per size in $d=4$, and several $10^7$ configurations per size at $\zeta=0$ in $d=5$.

\end{document}